# Exceptionally anisotropic thermal expansion in flat-band zero-dimensional hybrid perovskites

Huaxin Wu[1,†], Wenjie Liu[1,†], Qin Ling[1,†], Jiyang Fan[1,2,a)]

[1]School of Physics, Southeast University, 211189, Nanjing, People’s Republic of China

[2]Key Laboratory of Quantum Materials and Devices of Ministry of Education, Southeast University, 211189, Nanjing, People’s Republic of China

**ABSTRACT:** Achieving highly anisotropic thermal strain in solids remains a fundamental challenge, as conventional semiconductors typically exhibit thermal expansion anisotropy ratios, $\Delta\alpha/\alpha_{\text{ave}}$ (defined as the relative difference between linear expansion coefficients $\alpha$ along two crystallographic directions), below 1. Here, we report an unprecedented degree of thermal expansion anisotropy in hierarchical zero-dimensional hybrid perovskites, where colossal positive thermal expansion ($\alpha$ up to $+149 \times 10^{-6}\ K^{-1}$) and strong negative thermal expansion ($\alpha$ down to $-94 \times 10^{-6}\ K^{-1}$) coexist along different crystallographic axes, resulting in an anisotropy ratio reaching 5.6. This extreme anisotropy originates from orientation-dependent highly anharmonic phonon dynamics driven by hydrogen-bonding-dominated symmetry-broken local microforces and globally flat electronic bands that enforce electron localization. Distinct from purely covalent or ionic interactions, these complex microforces substantially amplify the thermal anisotropy within the hybrid perovskite framework. Between 120 and 560 K, the accumulated anisotropic strain yields a breathing-mode lattice response and triggers a cascaded structural transition. These results unravel the microscopic underlying mechanism responsible for the giant thermal anisotropy in hierarchical hybrid solids. They also guide designs of thermal strain materials for high-precision microelectromechanical systems, tunable optoelectronics, and strain-adaptive functional devices.

[†]These authors contributed equally to this work.

[a)]To whom correspondence may be addressed. Email: jyfan@seu.edu.cn

## INTRODUCTION

Microscopic thermal strain and macroscopic expansion in solids, arising from anharmonic lattice potentials,[1] is a fundamental property with profound technological implications. While typically positive and isotropic, anisotropic thermal expansion, where dimensions change unequally along different crystal axes, can induce damaging thermomechanical stress[2–11] or be harnessed for precise actuation in microelectromechanical and optical devices.[12–14] The achievements of pronounced and tunable thermal anisotropy in conventional solids (e.g., semiconductors, ceramics) remain a significant challenge, as their covalent or ionic bonding often restricts directional compliance.[15–21]

In contrast, soft crystals such as metal–organic frameworks and molecular crystals with weak directional interactions (van der Waals force or hydrogen bonds) are capable of exhibiting significantly large anisotropic thermal responses.[11,22] This suggests a material-design principle: introducing distinct types of atomic bonding within a single lattice may decouple thermal responses along different axes. The organic–inorganic hybrid crystals, which combine a structurally well-defined inorganic framework with softer organic motifs, embody this principle. Unlike their well-studied photophysical properties;[23–26] their thermomechanical properties, particularly the potential for extreme anisotropic thermal expansion (ATE) and its microscopic origin, are poorly understood.[27] Moreover, the possible correlation between such lattice dynamics and the material’s electronic structure has not been explored. It should be noted that rigid materials with reduced compliance can yield larger mechanical forces upon thermal expansion, whereas softer materials favor larger displacements at the expense of force output. Therefore, the relative virtues of soft and stiff systems are application-dependent, that is, depending on whether one is interested in displacements or forces. The soft materials are favorable for unstrained displacements.

Here, we report the discovery of colossal ATE in a class of hierarchically assembled zero-dimensional (0D) hybrid perovskites. These semiconductors simultaneously exhibit giant positive ($\alpha_{\parallel}$ up to $+149 \times 10^{-6}\ K^{-1}$) and negative thermal expansion ($\alpha_{\perp}$ down to $-94 \times 10^{-6}\ K^{-1}$), yielding an anisotropy ratio ($|2(\alpha_{\parallel} - \alpha_{\perp})/(\alpha_{\parallel} + \alpha_{\perp})|$) $> 5.6$. It far surpasses the modest anisotropy ($\ll 1$) of conventional semiconductors. We demonstrate that this behavior is driven by hydrogen-bonding-dominated symmetry-broken local forces, which drive highly anharmonic and anisotropic vibrations. It along with strong electron localization resulting from the globally flat electronic bands triggers a cascaded structural evolution from hybrid to inorganic phases upon heating.

## RESULTS AND DISCUSSION

The synthesized hierarchical crystal is composed of supramolecular units and void-filling small polar molecules. Each unit contains a $[TeCl_6]^{2-}$ octahedron sandwiched by two crown ether (18-crown-6, or $C_{12}H_{24}O_6$) molecules, forming a dumbbell-like assembly.[28–31] The $Cs^+$, which has a diameter (3.34 Å) larger than that of the crown ether cavity (2.6–3.2 Å),[30] bridges each crown ether ring to the octahedron, completing the ring–octahedron–ring motif. These zero-dimensional dumbbell units are interconnected by intervening small polar molecules, with two polar molecules weakly bound to the opposite crown-ether terminals of each dumbbell unit, thereby forming the final hierarchical structure.

Our exploration shows that polar molecules such as N,N-dimethylformamide (DMF) or dimethyl sulfoxide (DMSO) molecules, which can disassemble the inorganic $Cs_2TeCl_6$ (CTC) crystal composed of $[TeCl_6]^{2-}$ octahedrons and $Cs^+$,[32] are effective in constructing such organic–inorganic hybrid crystals. DMF yields the phase Iβ structure, which forms a three-dimensional framework of dumbbell units linked by void-filling DMF dimers. In contrast, DMSO produces phase Iα structure, consisting of parallel two-dimensional dumbbell-unit frameworks separated by bridging DMSO dimers. Single-crystal and powder X-ray diffraction (XRD) patterns (Fig. S1) confirm that the phase Iα and phase Iβ crystallize in the triclinic system (space group $P\bar{1}$) and the trigonal system (space group $R\bar{3}$), respectively (Tables S1 and S2). Unlike conventional crystals, these hierarchical architectures exhibit pronounced hydrogen-bonding and van der Waals interactions, which are critical for stabilizing their supramolecular organization. Because DMSO possesses a much larger dipole moment and a higher melting point than DMF, DMSO dimers form tighter bridges between adjacent 2D frameworks, leading to the phase Iα crystal.

The evolution of the powder XRD patterns with temperature for phases Iα and Iβ [Figs. 1(a) and 1(b)] reveals a cascaded phase evolution from 120 to 560 K. In phase Iβ, diffraction peaks such as (021), (110), and (101) at 210–400 K split into two closely spaced subpeaks at 120–210 K [Fig. 1(c)], while the overall structure and space group remain unchanged (Table S2). This indicates a transition from a higher-temperature monophase to a lower-temperature polymorphic biphase, supported by the near-equality of the integrated intensities of the biphase peaks to that of the monophase peak. Such polymorphic transitions, known in systems such as diyn-diol molecular crystals,[7] occur via local structural rearrangements that lead to the coexistence of two degenerate phases.

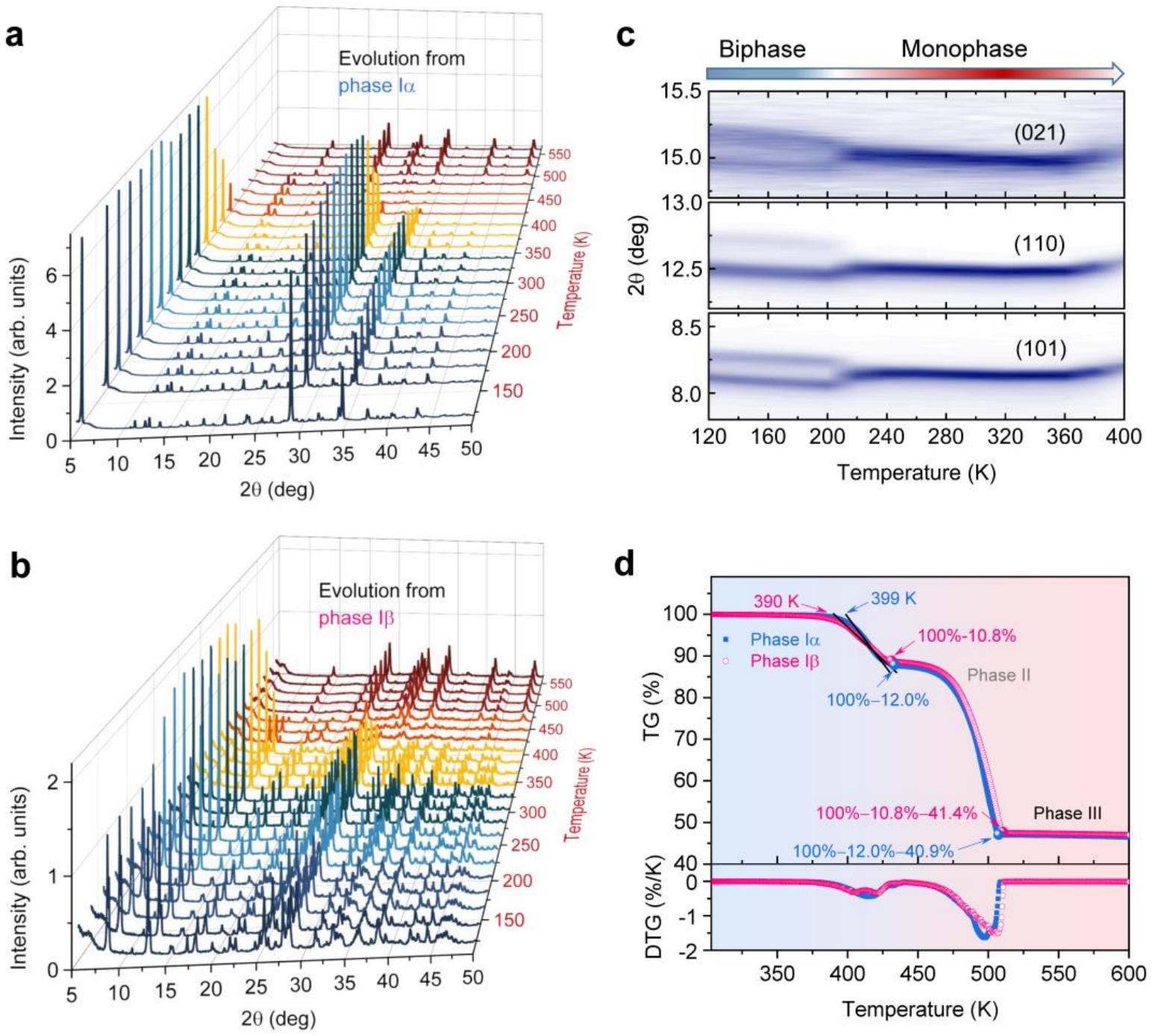

**FIG. 1. Phase evolution of the hierarchical crystals upon heating.** (a, b) Pseudocolor maps of temperature-dependent powder XRD patterns, illustrating the continuous structural evolution across the investigated temperature range. (c) Splitting of a high-temperature diffraction peak in phase Iβ into two distinct subpeaks, signaling the onset of a phase transition near 210 K. (d) Thermogravimetry (TG) and derivative thermogravimetry (DTG) curves, with tangents marked at key inflection points.

The transition temperature of phase Iβ (~213 K) is close to the melting point of DMF, suggesting a correlation with the DMF dimers occupying lattice voids, which can modulate the thermal expansion of the inorganic host.[3,9,33,34] In phase Iβ, DMF dimers occupy three degenerate configurations in the voids. At higher temperatures, these sites are randomly occupied; at lower temperatures, void contraction restricts random occupation, freezing each molecule into a specific configuration and producing biphase microdomains with slightly different lattice constants.

At higher temperatures, both hierarchical crystals show further evolution. Around 380 K, the diffraction peaks of the lower-temperature phase Iα and Iβ gradually disappear, while a new set of identical peaks emerges [Figs. 1(a) and 1(b)], indicating transformation into a common metastable phase II. Upon further heating to ~440 K, the phase II vanish and another set of peaks appears, matching those of the inorganic $Cs_2TeCl_6$ phase (phase III) composed of $[TeCl_6]^{2-}$ octahedrons (aside from several CsCl peaks). Thermogravimetric analysis (TGA) from 300 to 600 K [Fig. 1(d)] reveals two-stage mass loss for both crystals. The first-stage loss of 10.8% (phase Iβ) and 12.0% (phase Iα) corresponds well with the calculated mass fractions of DMF (11.41%) and DMSO (12.10%), indicating the diffusion of these small molecules out of the lattice and driving the transition from phase I to metastable phase II. The onset temperatures of mass loss (~399 K for DMSO, ~390 K for DMF) align with the XRD-determined transition temperatures. Unfortunately, the metastable phase could not be structurally resolved due to crystal fragmentation during single-crystal XRD. The second-stage mass losses of 41.4% (phase Iβ) and 40.9% (phase Iα) agree with the mass fractions of the crown ether groups (41.27% and 40.95%), confirming decoupling of the organic rings from the dumbbell units to yield the pure inorganic phase III. Complete loss of organic components by ~510 K is consistent with the second-stage transition by XRD at 520–560 K.

The thermal-expansion behavior of a crystal is governed by microscopic anharmonic interactions. The total potential energy can be partitioned into equilibrium, harmonic, and anharmonic contributions.[1,35] The anharmonic term scales as $U_{\mathrm{anh}} = \sum_{n=3}^{\infty} \frac{1}{n!} \sum_{\mu_1 \cdots \mu_n} \sum_{\boldsymbol{R}_1 \cdots \boldsymbol{R}_n} \frac{\partial^n U}{\partial u_{\mu_1}(\boldsymbol{R}_1) \cdots \partial u_{\mu_n}(\boldsymbol{R}_n)|_{u=0}} u_{\mu_1}(\boldsymbol{R}_1) \cdots u_{\mu_n}(\boldsymbol{R}_n)$, where $u(\boldsymbol{R}_i)$ is the displacement of the *i*th ion from its equilibrium position $\boldsymbol{R}$, and $\mu_i = x, y, z$. The nature of the interatomic forces determines the anharmonic coefficients, thereby controlling lattice vibration and thermal expansion. Strong anharmonicity beyond perturbative limits can fundamentally alter lattice transport properties.[36] Covalent or ionic crystals typically exhibit positive thermal expansion (PTE). Negative thermal expansion (NTE) is rare and has been observed in systems such as $CsPbBr_3$ nanoplatelet superlattices[37] and layered oxide perovskites.[38,39] For non-cubic crystals, thermal expansion is direction-dependent and described by the linear expansion coefficient $\alpha = \frac{1}{l}\left(\frac{\partial l}{\partial T}\right)_p = \frac{1}{3V}\left(\frac{\partial V}{\partial T}\right)_p$,[1] where $l$, $V$, $p$, and $T$ are separately interplanar spacing, lattice volume, pressure, and absolute temperature. The thermal strain upon heating is $\varepsilon_{\mathrm{th}} = \alpha\Delta T$.

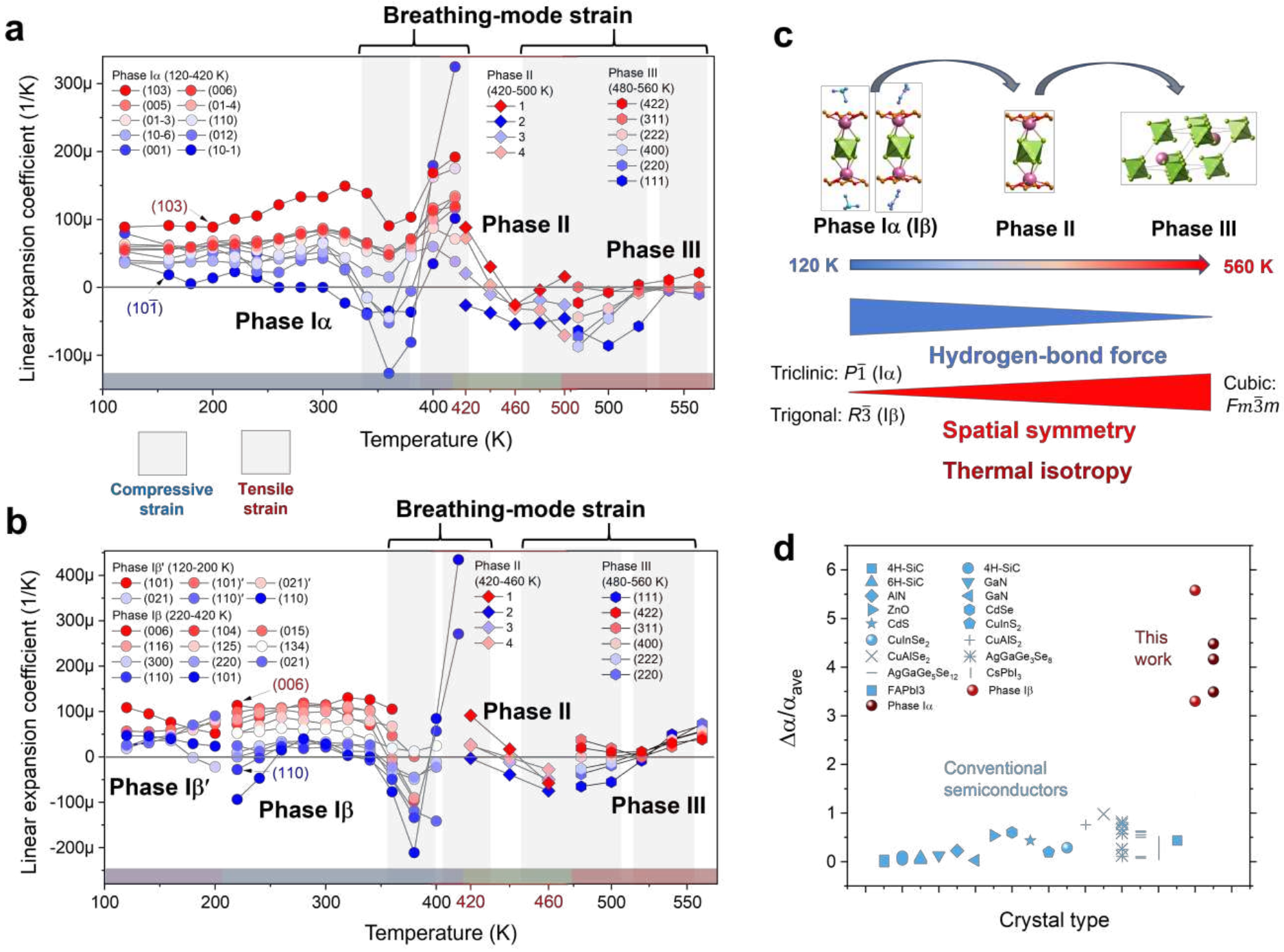

**FIG. 2. Phase evolution and lattice dynamics.** (a, b) Temperature-dependent linear thermal expansion coefficients for (a) phase Iα and (b) phase Iβ crystals, demonstrating their cascaded phase evolution across the temperature range of 120–560 K. Key lattice planes belonging to intermediate metastable phases are numerically labeled. Shaded blue and red regions indicate periods of pronounced lattice contraction and expansion, respectively. (c) Schematic illustration of the cascaded structural evolution. (d) Comparison of anisotropic thermal expansion between the studied hierarchical crystals and typical conventional semiconductors. The relative difference in the linear expansion coefficient ($\alpha$) for the hierarchical crystals is calculated between their most expansive (e.g., (006)/(103)) and least expansive (e.g., (110)/$(10\bar{1})$) lattice planes at representative temperatures.

The $\alpha$ values extracted from temperature-dependent XRD (120–560 K) are plotted in Figs. 2(a) and 2(b). For phase Iα, the (103) planes show giant PTE ($\alpha_{\parallel} \geq 100 \times 10^{-6}\ K^{-1}$), exceeding that of NaBr,[40] while the $(10\bar{1})$ planes exhibit near-zero expansion ($|\alpha_{\perp}| \leq 2 \times 10^{-6}\ K^{-1}$).[41] In phase Iβ, the low-temperature biphase peaks [(101)′/(110)′/(021)′] merge into monophase peaks [(101)/(110)/(021)] above ~220 K. Above this temperatures, most planes show strong PTE, except (101) and (110) which display NTE ($\alpha_{\perp} < 0\ K^{-1}$) between 220 and 250 K. The (006) planes exhibit the largest PTE. Above ~360 K (Iα) or ~380 K (Iβ), expansion weakens and planes undergo strong contraction, with maximum lattice collapse occurring at 360 K (Iα) or 380 K (Iβ). Subsequently, all planes entered a regime of accelerated expansion, peaking at ~420 K with $|\alpha|$ reaching 300–500 $\times 10^{-6}\ K^{-1}$. This sequence of local collapse followed by rapid inflation resembles a “breathing” mode, analogous to the explosive dynamics observed in supernovae,[42] though driven by electromagnetic rather than gravitational forces. Similar “breathing” effects have been reported in flexible metal-organic frameworks under gas adsorption.[6,43] Combined XRD and TGA indicate that at between 340 and 420 K, lattice expansion facilitates the outward diffusion of the void-occupying polar molecules, which bind loosely with the dumbbell framework via weak hydrogen bonds and van der Waals interactions. This decouples the organic sublattice from the dumbbell units, triggering the transition to metastable phase II at ~380 K. Around 460 K, crown-ether rings decouple from the dumbbell units, and the lattice undergoes a second, weaker “breathing” event before transforming into the inorganic phase III [Figs. 2(a) and 2(b)]. Above 520 K, nearly all planes resume PTE. Throughout the heating process from 120 to 560 K, the hydrogen-bonding forces that break spatial symmetry and enhance anharmonicity at low temperatures gradually diminish [Fig. 2(c)], leading to increased thermal isotropy, as seen in the reduced difference in $\alpha$ along different directions [Figs. 2(a) and 2(b)].

The anisotropy of thermal expansion is quantified by the relative difference $\Delta\alpha/\alpha_{\text{ave}} = (\alpha_{\text{a}} - \alpha_{\text{b}})/[(\alpha_{\text{a}}+\alpha_{\text{b}})/2]$, where $\alpha_{\text{a}}$ and $\alpha_{\text{b}}$ are coefficients along two crystallographic directions. The lower-temperature hybrid phases exhibit exceptionally large $\Delta\alpha/\alpha_{\text{ave}}$, reaching 5.6 for phase Iβ, in stark contrast to conventional semiconductors (< 1) [Fig. 2(d)].[16−21,44]

To elucidate the microstructural origin of this anisotropic expansion, we analyzed bond lengths and interaction energies among the building blocks.[45] For phase Iα, we compare the strongly expanding (103) planes and weakly expanding $(10\bar{1})$ planes [Fig. S2(a)]. A DMSO dimer bridges two dumbbell units of adjacent 2D frameworks approximately perpendicular to the (103) planes. The Hirshfeld surface mapped with the normalized contact distance $d_{\text{norm}}$ visualizes the spatial distribution of interaction strength around a molecule.[45] Here, $d_{\text{norm}} = (d_{\text{i}} - r_{\text{i}}^{\text{vdW}})/r_{\text{i}}^{\text{vdW}} + (d_{\text{e}} - r_{\text{e}}^{\text{vdW}})/r_{\text{e}}^{\text{vdW}}$, where $d_{\text{i}}$ ($d_{\text{e}}$) is the distance a point on the surface to the nearest internal (external) nucleus, and $r_{\text{i}}^{\text{vdW}}$ ($r_{\text{e}}^{\text{vdW}}$) is the corresponding van der Waals radius. The Hirshfeld surface for a DMSO molecule in the bridging dimer [Fig. S2(a)] reveals strong intramolecular binding with the dimer via short C–H···O hydrogen bond (interaction energy −43.5 kJ/mol). The dimer binds weakly to the adjacent dumbbell unit via a C–H···O hydrogen bond (−37.4 kJ/mol). In contrast, dumbbell units within the same 2D framework are linked by multiple C–H···Cl–Te hydrogen bonds with significantly stronger interaction energies (−85.8 to −101.0 kJ/mol). This pronounced direction dependence of interaction strength, arising from symmetry-broken hydrogen bonding, underlies the highly anisotropic thermal expansion of phase Iα. The three-dimensional energy framework [Fig. 3(a)] further illustrates this anisotropic interaction landscape.

For phase Iβ, the strongest and weakest expansion occur along the (006) and (110) planes, respectively [Fig. S2(b)]. The Hirshfeld surface analysis indicates weaker binding within the DMF dimers compared to DMSO dimers, consistent with longer C–H···O hydrogen bonds and a higher interaction energy (−20.8 kJ/mol) due to the lower polarity of DMF.[46] This explains why DMF dimer do not form tight 2D frameworks like DMSO, instead yielding the 3D phase Iβ structure. The DMF dimer also binds more weakly to the adjacent dumbbell unit (−21.1 kJ/mol). Meanwhile, C–H···Cl–Te hydrogen bonds between dumbbell units in adjacent (110) planes exhibit much stronger interaction (−99.9/−109.2 kJ/mol) [Fig. 3(b)], accounting for their limited thermal expansion.

Unlike purely covalent or ionic crystals, phases Iα and Iβ contain four types of interactions: covalent, ionic, hydrogen-bonding, and van der Waals forces, each with distinct distance dependences. The alternating sequence of different interactions along a given crystallographic direction breaks spatial-inversion symmetry on the atomic scale, resulting in strong anharmonicity of the overall potential and lattice vibrations, which manifests as large thermal expansion. The anharmonic interaction energy varies as $u(r) = \sum_{n=3}^{\infty} (1/n!)[\partial^n u(r)/\partial r^n]|_{r=r_0}(r - r_0)^n$, where $r_0$ is the interatomic distance. Because ionic ($\propto -r^{-1}$),[1] hydrogen-bonding ($\propto -r^{-2}$),[47] and van

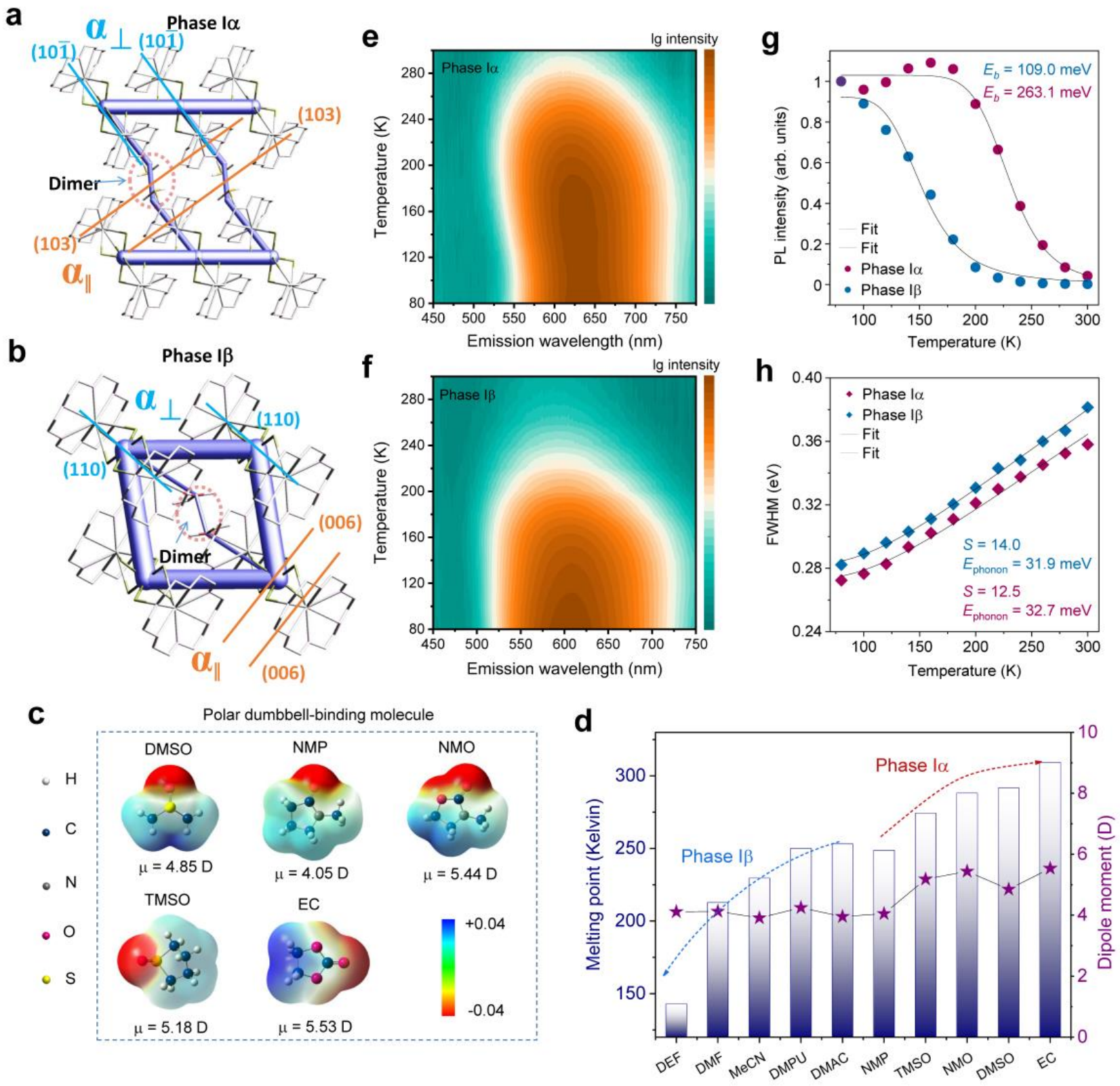

**FIG. 3. Origins of thermal expansion anisotropy and temperature-dependent luminescence.** (a, b) Interaction-energy diagrams illustrating orientation-dependent energies governed by hydrogen bonding between structural units (dumbbells or polar molecules); cylinder radii are proportional to the magnitudes of interaction energies. (c) Electrostatic potential distribution and dipole moments (in Debye, D) for various polar molecules that can bind dumbbell units to form

phase Iα-type crystals. (d) Plot of melting points of different polar molecules and their calculated dipole moments, showing how these parameters determine the formation of phase Iα-type or phase Iβ-type crystal structures. (e, f) Pseudocolor contour maps of temperature-dependent photoluminescence (PL) spectra (log-scale intensity, excited at 400 nm) from 80 to 300 K. (g) Normalized integrated PL intensity and (h) full width at half maximum (FWHM) as functions of temperature.

der Waals ($\propto -r^{-6}$) interactions scale differently with $r$, mixed-bond sequences such as $Te^{4+} \leftrightarrow$ Cl···H–C in these hybrids produce greater anharmonicity than purely covalent or ionic systems. Moreover, the local, direction-dependent hydrogen-bonding interactions between octahedrons, organic rings, and polar molecules break rotational symmetry, leading to the observed high anisotropy in thermal expansion. Experimentally, we find that various small polar molecules can serve as bridging units to form either phase Iα-type (larger dipole/melting point) or phase Iβ-type (smaller dipole/melting point) crystals, as summarized in Fig. 3(d). Highly polar molecule with terminal oxygen atoms favor anisotropic hydrogen-bonding networks that stabilize 2D layered architecture of phase Iα [Fig. 3(c)].

To gain deeper insights into how hydrogen-bonding-dominated microforces control the phase transition behavior, based on single-crystal XRD data, we performed DFT calculations of microscopic interaction energies for a single DMF molecule within a dimer, including its interactions with surrounding eight nearest dumbbell units and the partner DMF molecule at 160, 260, and 330 K (Fig. S3). The primitive cells and voids expand with increasing temperature, while the DMF dimer progressively enlarges ($d_{\text{N}\cdots\text{N}}$: from 3.54 to 3.95 to 4.30 Å) and tilts toward the dumbbell framework ($d_{\text{mean plane}}$: from 3.34 to 3.09 to 1.78 Å), indicating a redistribution from dimer contacts to DMF–framework contacts. In phase I the DMF dimers take three degenerate configurations in the voids. At higher temperatures above ~220 K, these sites are randomly occupied; at lower temperatures, void contraction restricts the random occupation, freezing each DMF molecule into a specific configuration and producing biphase microdomains with slightly different lattice constants. The calculation shows that the DMF–DMF interaction evolves from strong attraction at 160 K (–18.7 kJ/mol) to weak attraction at 260 K (−6.1 kJ/mol) and to repulsion at 330 K (+45.4 kJ/mol) owing to the variation of the DMF–DMF configuration (Fig. S3). Similarly, the interaction strength of the DMF–dumbbell unit changes with temperature: for example, the interaction of one DMF–dumbbell unit changes from –6.9 to −1.9 and to 4.1 kJ/mol, and that of another changes from –6.8 to 0.2 and to 17.9 kJ/mol. The calculated Hirshfeld surfaces and 2D fingerprints indicate that H···H and H···O contacts dominate the close contacts, particularly at higher temperatures (Figs. S4 and S5). When approaching the phase transition temperature of 380 K, the H···H population (in the red-rectangle region of Fig. S4) grows, and the reduced H···H distance is smaller than the sum of the van der Waals radii (2.4 Å) of two H atoms, indicative of H···H repulsion which destabilizes the dimer. The DMF molecule experiences repulsive interactions with five out of nine adjacent structural units at 330 K. It originate from their highly contrasted expansion rates and this facilitates diffusion of the DMF molecules out of the lattice, triggering the phase transition from phase Iβ to phase II.

The structural difference between phases Iα and Iβ also influences their optical properties. Phase Iα crystals exhibit significantly stronger photoluminescence (PL) than phase Iβ. In $ns^2$-ion halides composed of isolated polyhedrons, such as $[TeCl_6]^{2–}$, emission typically arises from self-trapped excitons (STEs).[48] The excitation spectrum involves the A (doublet), B (singlet), and C (triplet) bands resulting from Jahn–Teller splitting (Fig. S6).[49] UV–Vis absorption and PL excitation (PLE) spectra of phases Iβ, Iα, and III are similar (Fig. S7), as the band-edge states are dominated by the isolated $[TeCl_6]^{2–}$ octahedrons. The absorption onset at ~500 nm corresponds to the A-band ($^1S_0 \rightarrow {}^3P_1$) transition. Time-resolved PL decays are well fitted by a stretched-exponential function $I(t) = I_0 \, exp[-(t/\tau)^{1/h}]$ (Fig. S8), where $\tau$ and $h$ are constants.[50] The average lifetimes [$\tau_{\text{ave}} = h \times \tau \times \Gamma(h)$, $\Gamma$: gamma function] are 314.8 (Iβ), 280.9 (Iα), and 77.1 ns (III) (Table S3). The PL quantum yield (QY) of the phase Iα crystals (1.42%) is over two orders of magnitude higher than that of phase Iβ (< 0.01%). From $\tau_{\text{ave}}$ and QY, we derive radiative ($k_r$) and nonradiative ($k_{nr}$) transition rates (Table S4). Both phases Iβ and Iα have similar $k_{nr}$, but $k_r$ for Iα is two orders of magnitude bigger, explaining its higher QY. The long radiative lifetime (~$10^{-3}$–$10^{-5}$ s) is characteristic of the spin-forbidden $^3P_1 \rightarrow {}^1S_0$ transition. The nonradiative transition rates on the order of $10^{-3}$ $ns^{-1}$ indicate the presence of numerous nonradiative centers.

Temperature-dependent PL spectra from 80 to 300 K are shown in Figs. 3(e) and 3(f) for phases Iα and Iβ. Each spectrum is well described by a single Gaussian, indicating a single emission mechanism. The PL peak shifts slightly to higher energy with increasing temperature. The integrated PL intensity follows the Arrhenius relation $I(T) = I_0/[1 + A \, exp(-E_b/k_BT)]$,[51] yielding activation energies $E_b$ of 109.0 meV (Iβ) and 263.1 meV (Iα) [Fig. 3(g)]. The larger $E_b$ for phase Iα indicates strong exciton localization, consistent with its 2D framework. The PL linewidth broadens with temperature as $2.36\sqrt{S}E_{\text{phonon}}\sqrt{\coth(E_{\text{phonon}}/2k_BT)}$, where the Huang–Rhys factor $S$ quantified electron–phonon coupling.[52] Fitting gives $E_{\text{phonon}} \approx 31.9/32.7$ meV [Fig. 3(h)], close to the energy of the $E_g$ antisymmetric stretching mode (29.8 meV) of the $[TeCl_6]^{2-}$ octahedron.

The extreme anisotropic strain often causes irreversible fatigue that deteriorates the optoelectronic performance, hence we evaluated the cycling stability and recoverability of phase Iα under repeated thermal loading. As shown in Fig. S9, repeated thermal cycling of phase Iα between 303 and 333 K produced only modest changes: the PL spectrum remained unchanged, the average lifetime varied slightly, while the PL QY decreased by 6.6% at 25 cycles and 37.8% at 55 cycles. As phase Iα turned into phase II, the PL diminished substantially. The treatment of phase II with the DMSO molecules yielded recovery of phase Iα and restored the PL, with recovered lifetime and PL QY comparable to that of the as-synthesized phase-Iα sample. The slight decrease in performance may be related to the treatment-generated defects that serve as carrier traps. We further performed fluorescence microscopy of the single crystal of phase Iα prior to and after heating (Fig. S10). Under UV-light illumination, the surface of the pristine phase-Iα crystal exhibited uniform orange emission of self-trapped excitons. After heating at 433 K for 30 s (phase conversion from Iα to II), the PL of some isolated domains on the crystal surface turned weaker. These domains are locally nucleated phase II caused by diffusion of the DMSO molecules out of the lattice of initial phase Iα. The coexistence of bright phase Iα and faint phase II indicates spatial heterogeneity during the transformation process. This nonuniformity in phase indicates that the cascaded phase evolution proceeds via nucleation at multiple individual sites rather than via the propagation of a single nucleated domain. To elucidate the detailed kinetics of the phase evolution, the challenge is the deterioration of the crystals by the high-energy beams during the examination.

The thermal occupation of energy levels and the spatial distribution of the band-edge carrier wavefunctions significantly influence crystal stability and are correlated with structural phase transitions. To probe this relationship, we measured the work functions of the hierarchical crystals using Kelvin probe force microscope, which records the contact potential difference (CPD, $V_{CPD}$) between the sample and the microscope tip according to $V_{CPD} = (\varphi_T - \varphi_S)/e$, where $\varphi_T$ and $\varphi_S$ denote the work functions of the tip and the sample, respectively. Two-dimensional CPD mapping reveals distinct values of ~94 and 217 mV for the phase Iβ and phase Iα crystals, respectively (Fig. S11), indicating a smaller work function and thus a higher Fermi level in phase Iα.

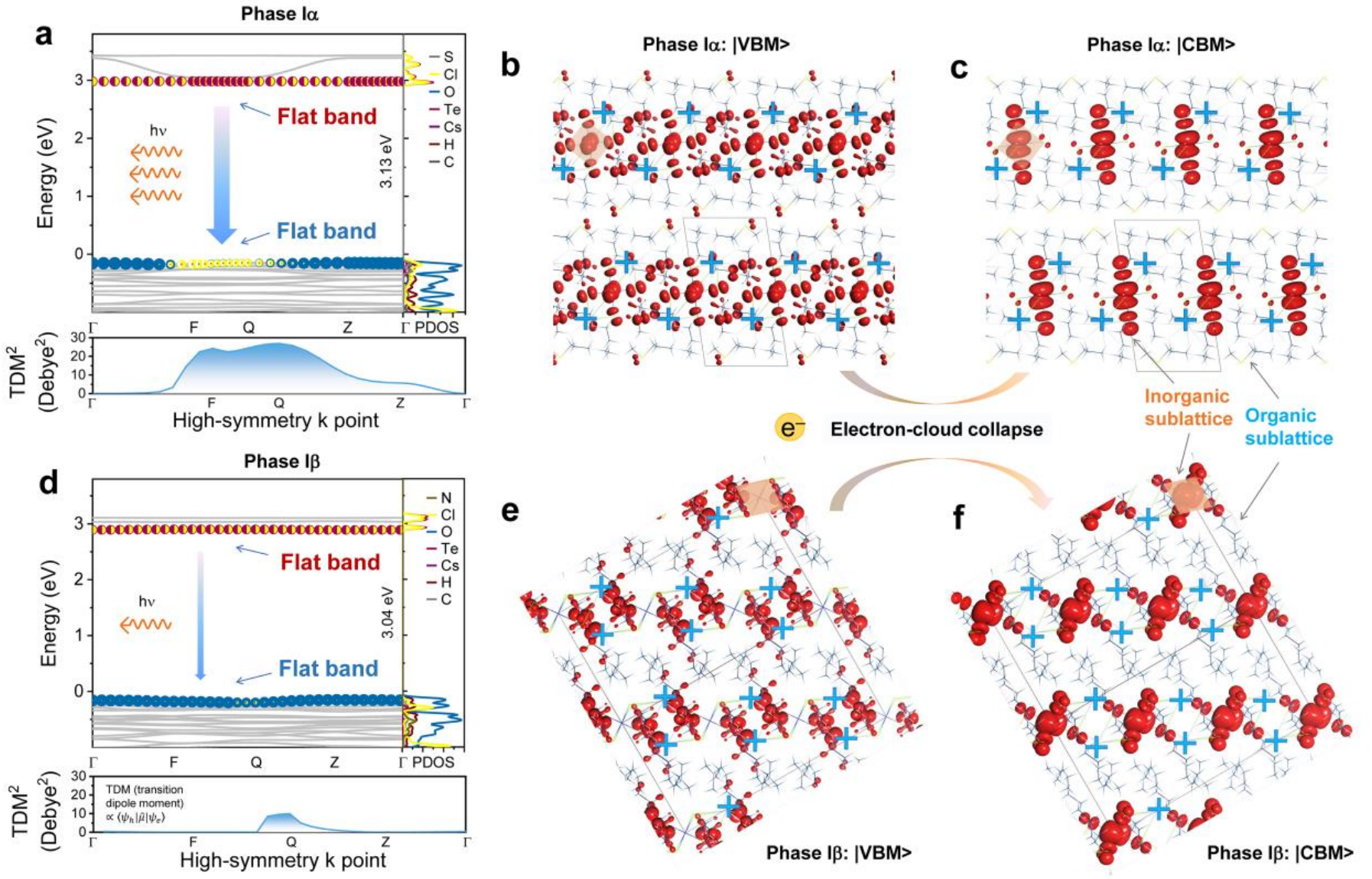

**FIG. 4. Electronic structure and carrier localization.** DFT-calculated electronic structures, atom-projected density of states (DOS), and squared transition dipole moments (TDM) between the highest occupied and lowest unoccupied states for (a) phase Iα and (d) phase Iβ crystals. Red, yellow, and blue circles represent contributions weighted by Te, Cl, and O atoms, respectively. Isosurfaces of electron density for the (b, e) highest occupied and (c, f) lowest unoccupied orbitals at the high-symmetry point F. Organic units are shown as blue wireframes; only one representative unit of each octahedral sublattice is displayed within a shaded parallelepiped. Positive charges of cesium ions are indicated by plus signs.

Density functional theory (DFT) calculations confirm that both crystals are perfect flat-band semiconductors, i.e., their valence and conduction bands remain completely flat across all high-symmetry paths in the Brillouin zone [Figs. 4(a) and 4(d)]. A flat band is characterized by a constant energy independent of crystal momentum, yielding carriers with nearly zero group velocity and diverging effective mass. Such systems attract considerable interest due to emergent phenomena including unconventional superconductivity and correlated insulating states.[53] Flat bands may arise when a sublattice is only weakly perturbed or deformed by the surrounding atomic or orbital environment. The design and synthesis of materials hosting flat bands is crucial for exploring strongly correlated effects and quantum device applications, though it remains a substantial challenge.[54] In the present hierarchical crystals, the isolated dumbbell units form an electronically screened sublattice that is only weakly coupled to the interstitial polar molecules, leading to the rare coexistence of globally flat valence and conduction bands. The higher dimensional (1D/2D) hybrid perovskites are composed of vertex-sharing octahedrons, as a result, the strong electronic coupling between adjacent octahedrons accommodates more delocalized electron wavefunctions with more dispersive energy bands. Additionally, the weaker symmetry-broken microforces dominated by hydrogen forces would play a less important role in such ionic-bonding-dominated crystals. Therefore, both globally flat bands and anisotropic thermal expansions are expected to be the most remarkable in 0D hybrid crystals comprising isolated octahedrons separated by small polar molecules.

The calculated effective electron (hole) masses at the conduction-band minimum (CBM) and valence-band maximum (VBM) are as large as $159.4m_0$ ($14.8m_0$) and $30.3m_0$ ($22.5m_0$) for phases Iα and Iβ, where $m_0$ is the free-electron mass (Table S5). Their bandgaps are 3.13 and 3.04 eV, characteristic of wide-gap semiconductors. Atom-projected density of states (DOS) analysis [Figs. 4(a) and 4(d)] shows that the CBM states in both phases are predominantly localized on the isolated octahedrons, whereas the VBM states are distributed over both octahedrons and organic units. Element-weighted contributions reveal a markedly higher involvement of organic orbitals, especially the crown-ether rings, in the VBM of phase Iβ compared with phase Iα. Electron-density isosurfaces for the lowest unoccupied and highest occupied states at the high-symmetry point F corroborate these assignments [Figs. 4(b), 4(c), 4(e), 4(f)].

Relative to phase Iβ, phase Iα exhibits substantially greater spatial overlap between the VBM and CBM states, leading to a larger electric-dipole-moment matrix element $\langle\psi_e|\hat{\boldsymbol{\mu}}|\psi_h\rangle$ connecting Bloch states $\psi_e$ (conduction band) and $\psi_h$ (valence band), where $\hat{\boldsymbol{\mu}}$ is the dipole-moment operator.[52] Accordingly, the squared transition dipole moment (TDM) is significantly larger in phase Iα than in phase Iβ [Figs. 4(a) and 4(d)]. This difference directly correlates with their contrasted radiative recombination rates. Within the framework of Fermi’s golden rule and a Maxwell–Boltzmann distribution, the temperature-dependent radiative-recombination rate for an exciton can be expressed as $k_r(T) = \frac{ne^2\omega^2}{3\varepsilon_0 m_0 c^3}|\langle\psi_e|\hat{\boldsymbol{\mu}}|\psi_h\rangle|^2(\frac{\mu}{M}E_b)^{3/2}\left[(1 - e^{-\Delta E/k_BT})/\Delta E\right]$, where $E_b$, $\mu$, $M$ are the exciton binding energy, reduced effective mass, and total effective mass, respectively; $n$, $\omega$, and $\Delta E$ denote the refractive index, emitted-photon frequency, and PL linewidth.[55] This relation confirms that the large TDM of phase Iα yields a considerably higher radiative-transition rate.

The electron-density isosurfaces further show that the electron wavefunction becomes more localized after a transition from the VBM to the CBM [Figs. 4(b), 4(c), 4(e), 4(f)]. Consequently, as temperature increases, a growing fraction of the relatively delocalized valence-band electrons, which help to balance the positively charged ions (notably $Cs^+$) to maintain lattice equilibrium, become strongly localized upon thermal excitation. This decoupling of the negatively charged band-edge electrons from the positive $Cs^+$ ions destabilizes the lattice and thus promotes phase conversion.

In parallel, the strongly anisotropic thermal expansion of the hierarchical crystal induces pronounced lattice strain along the direction of the DMSO (phase Iα) or DMF (phase Iβ) dimer chains, owing to the much larger expansion of the (103) planes in phase Iα and the (006) planes in phase Iβ compared with other crystallographic planes. This anisotropic strain is the primary driver of the phase evolution. Therefore, the combined effects of anisotropic anharmonicity and flat-band-induced electron localization fully account for the observed lattice “breathing” and cascaded phase transitions in the original hierarchical crystals upon heating.

What does the colossal anisotropic thermal strain mean when such 0D hybrid materials are used in device integrations? When they are integrated onto rigid substrates, the thermal strain mismatch may cause interfacial stress, leading to defects, cracking, delamination, or catastrophic failure.[56,57] To overcome this, one can adopt the strain engineering approaches such as annealing, chemical crosslinking, and strain compensation.[57–59] Moreover, the compliance of the hybrid lattice is favorable for mitigating the stress accumulation by accommodating deformation. For applications requiring force transfer to rigid components, mitigating interfacial strain mismatch is critical. In such cases, additional interfacial engineering strategies such as employing buffer or graded interlayers are necessary.[60] The large anisotropic displacements enabled by these materials present an advantage for unrestrained or flexible device architectures. The low-temperature solution synthesis and giant tunable anisotropic thermal strain of these 0D hybrid perovskites are attractive for standard semiconductor processing (vacuum deposition or photolithography) and stress engineering; however, their soft hydrogen-bonded and solvent-sensitive frameworks may require polymer barriers or amorphous layers, as in halide-perovskite photolithography and deposition, to endure aqueous developers and retard the interdiffusion at the interface.[56,60–62]

## CONCLUSIONS

In summary, we have discovered extreme anisotropic thermal expansion in hierarchical zero-dimensional hybrid semiconductors, featuring simultaneously colossal positive and negative linear expansion coefficients that produce a record-high anisotropy ratio. This behavior originates from symmetry-broken local forces that generate strongly anharmonic potentials, while the presence of globally flat electronic bands and the resulting strongly localized charge density further amplify the inherent lattice anharmonicity. Upon heating, the accumulated anisotropic strain drives a breathing-mode-like lattice dynamic of collapse and reinflation, initiating a cascaded structural evolution.

Our findings establish a direct, causal link between symmetry-broken microscopic interactions, electronic band topology, and macroscopic thermodynamic response in hierarchical materials. This work introduces a new materials-design paradigm in which giant and tunable thermal-expansion anisotropy is intrinsically coupled to flat-band electronic structures. This insight opens promising avenues for the development of advanced microelectromechanical systems, precision optical devices, and adaptive smart composites.

## SUPPLEMENTARY MATERIAL

See the supplementary material for experimental detail, characterization methods, and additional structural and optical characterizations.

## ACKNOWLEDGMENTS

This work has been supported by the National Natural Science Foundation of China No. 12274076.

## AUTHOR DECLARATIONS

### Conflict of Interest

The authors have no conflicts to disclose.

## DATA AVAILABILITY

The data that support the findings of this study are available within the article and its supplementary material.